\documentclass{jfm}

\usepackage{orcidlink}
\usepackage{graphicx}
\usepackage{newtxtext}
\usepackage{newtxmath}
\usepackage{natbib}
\usepackage{hyperref}
\hypersetup{
    colorlinks = true,
    urlcolor   = blue,
    citecolor  = teal,
}

\newcommand{\RomanNumeralCaps}[1]
\linenumbers

\title{Spectral filtering above active carpets: universal Stokes propagation and source-dependent scaling}

\author{Juan Pablo Carrillo-Mora\aff{1,2}, Pablo S. Moya\aff{3} \and Francisca Guzm\'an-Lastra\aff{3} \corresp{\email{fguzman@uchile.cl}}}

\affiliation{\aff{1}Condensed Matter Physics Department, Universitat de Barcelona, Barcelona, Spain
\aff{2}University of Barcelona Institute of Complex Systems (UBICS), Barcelona, Spain
\aff{3}Departamento de F\'isica, Facultad de Ciencias, Universidad de Chile, Santiago, Chile}

\renewcommand{\footerflagdefns}[1]{}

\begin{document}
\maketitle

\begin{abstract}
Microswimmers gather at boundaries, from sediments, biofilms and host mucosa to the ocean surface microlayer and microfluidic channels, forming dense active carpets that stir the surrounding fluid and regulate transport to the boundary. It remains unexplored how far each scale of this stirring reaches, and what the distant flow retains of its source. We resolve the flow energy spectrum versus height above two contrasting carpets, interacting point-force dipoles above a no-slip wall and a dense monolayer of resolved pusher squirmers whose turbulent-like flow evolves in time beneath a liquid--liquid interface. Surprisingly, the swimmer-free fluid treats both alike, as a low-pass Stokes filter in which each mode decays exponentially at a rate equal to its wavenumber. Consequently, a single exponent $\alpha$, the small-wavenumber slope of the radiated spectrum, sets the algebraic decay of the velocity variance and the linear growth of the energy-containing scale. Its limiting value, $\alpha_{\infty}=2m-3$, follows from the $r^{-m}$ far field of one swimmer and its image, and unifies the $z^{-4}$ and $z^{-2}$ laws. Interactions between dipoles alter the flow aloft only by rearranging the swimmers, whereas aligned squirmers emit in phase and radiate $2.6$ times more toroidal energy than any incoherent superposition allows. A viscosity contrast at the interface modulates mainly the small scales that the filter removes first. Decay rates aloft carry no information about the source, but $\alpha$ does, and a height scan of the velocity variance reads the state of a microbial layer from the flow it drives into its environment.
\end{abstract}

% \begin{keywords}
% Authors should not enter keywords on the manuscript, as these must be chosen by the author during the online submission process and will then be added during the typesetting process (see \href{https://www.cambridge.org/core/journals/journal-of-fluid-mechanics/information/list-of-keywords}{Keyword PDF} for the full list).  Other classifications will be added at the same time.
% \end{keywords}

\section{Introduction}
\label{sec:intro}

Microorganisms are rarely distributed uniformly in their habitat. Bacteria and microalgae accumulate at its boundaries, on sediments and submerged surfaces, in early-stage biofilms, and in the surface microlayer of lakes and oceans, where they can concentrate into slicks \citep{cunliffe2013,wurl2016,voskuhl2022}. Such accumulation is not restricted to natural waters. Motile bacteria penetrate and colonise mucus layers \citep{figueroamorales2019}, swarming bacteria spread over the surfaces of urinary catheters \citep{jones2004}, and concentrated suspensions confined in drops and channels organise into collective flows \citep{wioland2013}. Hydrodynamic attraction and steric confinement hold swimmers at such boundaries \citep{lauga2009,elgeti2015}, where their density can exceed the bulk value several times over \citep{berke2008}. Whether attached to a substrate or trapped beneath a fluid interface, such a layer is a thin, dense sheet of force-generating swimmers held at a boundary, with swimmer-free fluid beyond it. The resulting active carpets \citep{darnton2004,mathijssen2018} stir the fluid they do not occupy, with consequences for nutrient uptake, molecular fluxes and the aggregation of passive matter \citep{mathijssen2018,guzmanlastra2021,aguayo2024,barros2026}. When the swimmers are dense, this stirring can become collective and turbulent-like. How far the signature of such a layer reaches into the fluid above it, and what that fluid still remembers of the swimmers below, motivate this work.

The established description of this flow represents each swimmer as a point-force multipole together with the image system required by the boundary \citep{spagnolie2012,mathijssen2016}, treats the positions and orientations as independent random variables, and sums the contributions. The velocity variance then decays with the distance $z$ from the carpet as $z^{-4}$ above a no-slip wall \citep{guzmanlastra2021} and as $z^{-2}$ beneath a free surface \citep{aguayo2024}, and follows no single power law beneath a liquid--liquid interface \citep{barros2025,barros2026}. In all of this work, however, the swimmers are independent by construction, and the spatial structure of the flow has been characterised in real space only. Dense layers of swimmers, moreover, often lie beneath a fluid--fluid interface rather than above a solid wall \citep{desai2020,barros2025}, which raises the further question of how much of their signature crosses it.

A dense layer of pushers need not remain a superposition of independent swimmers. The long-range coupling between extensile force dipoles destabilises a suspension at long wavelengths \citep{simha2002,saintillan2008}, and at sufficient concentration the suspension develops active turbulence, a chaotic multiscale flow at vanishing Reynolds number that is sustained by the active stress rather than by an inertial cascade \citep{wensink2012,dunkel2013,bratanov2015,alert2020,alert2022}. Whether this flow carries an intrinsic length scale is itself debated. In dilute suspensions of \textit{Escherichia coli}, vortices and jets grow nearly linearly with confinement height over more than two orders of magnitude and without saturation, so bacterial turbulence appears to be scale-free \citep{perezestay2026}. Particle-resolved simulations reach this state in quasi-two-dimensional geometries by confining swimmers in a narrow slit between two walls \citep{qi2022,zantop2022}, leaving no swimmer-free fluid to observe. Experiments with bacteria trapped at an air--water interface, by contrast, show that the fluid beneath a turbulent monolayer matters. There, the in-plane flow becomes compressible, and the vortex size is set by the coupling between the interfacial flow and the three-dimensional flow below, growing with liquid depth before saturating \citep{yin2026}. Sheets of swimmers whose motion is restricted to a plane are closer to the carpet geometry. Embedded in an unbounded fluid, such a sheet becomes unstable at the smallest available scale \citep{skultety2024}, and between two no-slip walls it develops collective motion with only short-ranged order \citep{bardfalvy2024}.

These two lines of work have not met in the geometry in which the question arises naturally. It thus remains largely unexplored what flow a dense, interacting carpet radiates into the swimmer-free fluid above it, and what that flow retains of its source. To our knowledge, the energy spectrum above a layer of swimmers held at a boundary has not been reported as a function of height. Its real-space counterparts are known for independent swimmers, namely a correlation length that grows linearly with height and a two-point correlation that collapses when the in-plane separation is scaled by the height \citep{mathijssen2018}.

We start with the assumption that the fluid above the carpet contains no swimmers. The flow there obeys the source-free Stokes equations, so each in-plane Fourier mode is carried upward by a propagator independent of the activity below, so a mode of wavenumber $k$ decays over a height of order $1/k$, whatever generated it. The fluid between the carpet and the plane of observation therefore acts as a low-pass filter, whose cut-off moves to smaller wavenumbers as the height increases. The decay rates are universal. A source can imprint on the flow aloft the spectrum that enters the filter, particularly how that spectrum rises at small wavenumbers, because only long wavelengths survive. A related low-pass behaviour has been identified for an active nematic film coupled by friction to a liquid substrate \citep{spera2026}; here the filter is the swimmer-free fluid itself, and its cut-off depends on the observation height.

\begin{figure}
  \centerline{\includegraphics{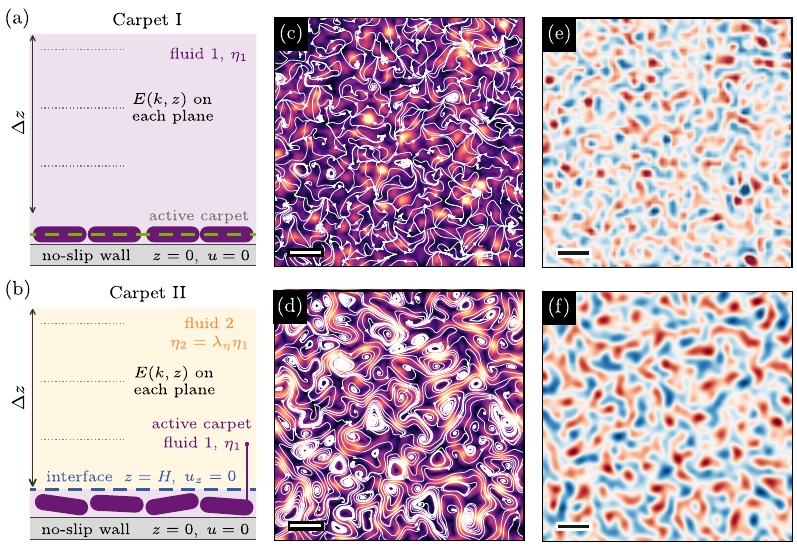}}
  \caption{The two model carpets. (\textit{a},\textit{b}) Geometry: a layer of pusher swimmers lies just above a planar no-slip wall, and the energy spectrum is measured on horizontal planes at heights $\Delta z$ above the layer. In carpet~I (\textit{a}), the swimmers move within a plane (dashed line), and the fluid above them is unbounded. In carpet~II (\textit{b}), they are confined between the wall and a flat, non-deformable liquid--liquid interface at $z=H$, where the normal velocity vanishes, and tangential flow is transmitted subject to the viscosity ratio $\lambda_{\eta}=\eta_2/\eta_1$. (\textit{c}--\textit{f}) Instantaneous flow at the steady state in the plane of the swimmers for the non-interacting carpet~I at area fraction $\phi = n(3+\pi/4)r_p^2 = 0.379$ (\textit{c},\textit{e}) and for carpet~II at $\phi=0.653$ (\textit{d},\textit{f}), over the same area of $32\times32$ swimmer lengths $\ell$ and coarse-grained at the scale $\ell$: (\textit{c},\textit{d}) speed $|\boldsymbol{u}_{\parallel}|$, from dark to bright, with streamlines in white; (\textit{e},\textit{f}) vertical vorticity $\omega_z$ divided by its root-mean-square value, with blue and red for the two signs. The scale bars are four swimmer lengths long. The flow of the dipole carpet is granular at the scale of the spacing between swimmers, whereas the squirmer carpet organises into recirculating structures several swimmer lengths across.}
  \label{fig:models}
\end{figure}

In this paper, we test this picture on two models that share one geometry and differ in almost everything else (figure~\ref{fig:models}). Carpet~I is the canonical active-carpet model, a layer of point force dipoles above a no-slip wall \citep{blake1971image}, to which we add hydrodynamic and steric interactions between the swimmers, separately and together. Carpet~II is a dense monolayer of resolved prolate pusher squirmers, simulated with the lattice-Boltzmann method, whose flow organises into recirculating structures several swimmer lengths across; it is bounded above by a flat liquid--liquid interface of viscosity ratio $\lambda_{\eta}$. Carpet~II departs qualitatively from all previous descriptions of active carpets, including our own. There, the swimmers were independent, with positions and orientations drawn as random variables \citep{guzmanlastra2021,aguayo2024,barros2025,barros2026}, or their collective motion was prescribed, or obtained from a dry model onto which the dipolar flows were superposed afterwards \citep{mathijssen2018}. In the more recent work, time-correlated collective motion such as bacterial turbulence was explicitly set aside \citep{barros2026}. In carpet~II, by contrast, the squirmers swim, rotate, and collide under the flow they generate themselves, and the layer sustains, in time, a chaotic, turbulent-like flow that emerges from hydrodynamics alone. We can therefore ask, for the first time in this geometry, what an active-turbulent carpet radiates into the fluid it does not occupy.

Our findings reveal that, despite their differences, both carpets are seen through the same filter, which we verify without adjustable parameters over up to eleven decades of energy. Because only long wavelengths survive, the whole remaining height dependence of the flow is set by one exponent, $\alpha$, the slope with which the radiated spectrum rises at small wavenumber. Its limiting value follows from the far field of a single swimmer and its image, $\alpha_{\infty}=2m-3$ for a far field that decays as $r^{-m}$, and this one relation recovers both the $z^{-4}$ law above a rigid wall \citep{guzmanlastra2021} and the $z^{-2}$ law beneath a free surface \citep{aguayo2024}. The source enters through the measured value of $\alpha$, and here the two carpets part ways. Interactions between point dipoles change the flow aloft only by rearranging the swimmers. The squirmers, by contrast, align with their neighbours and emit in phase, so that their carpet radiates $2.6$ times more toroidal energy than any incoherent superposition of the same swimmers could, a collective effect that lies outside the established description.

Our objectives are twofold. First, we establish what the source-free propagator imposes on the flow above any carpet (\S\,\ref{sec:propagator}), and, after describing the two models (\S\,\ref{sec:models}), we verify these laws without adjustable parameters (\S\,\ref{sec:filter}) and show that a single exponent of the input spectrum sets the remaining height dependence (\S\,\ref{sec:exponent}). Second, we identify what the source contributes to that spectrum (\S\,\ref{sec:source}). Interactions between dipoles act only through the arrangement of the swimmers, whereas the squirmers align with their neighbours and radiate coherently. We then quantify how much of the flow crosses the interface (\S\,\ref{sec:interface}). Finally, we discuss our findings and draw conclusions (\S\,\ref{sec:conclusions}).

\section{The source-free Stokes propagator}
\label{sec:propagator}

The fluid above an active carpet contains no swimmers, so the Stokes equations alone determine how the flow changes with height. In this section, we derive consequences independent of the layer below and identify the one source property that survives propagation.

\subsection{Two components and their decay laws}
\label{sec:laws}

Consider an incompressible fluid of viscosity $\eta$ that occupies the region above a horizontal layer of swimmers, is periodic in the two horizontal directions and is free of forces. Its velocity $\boldsymbol{u}$ and pressure $p$ satisfy
\begin{equation}
  \eta\nabla^{2}\boldsymbol{u}=\bnabla p,\qquad \bnabla\bcdot\boldsymbol{u}=0.
  \label{eq:stokes}
\end{equation}
We denote $\Delta z$ as the height above the top of the layer, $\boldsymbol{k}$ as the in-plane wavevector with $k=|\boldsymbol{k}|$, and use a hat to denote the in-plane Fourier amplitude at a given height. The velocity can be written as the sum of a toroidal and a poloidal part,
\begin{equation}
\boldsymbol{u}=\bnabla\times(\psi\,\hat{\boldsymbol{z}})+\bnabla\times\bnabla\times(\chi\,\hat{\boldsymbol{z}}),
  \label{eq:decomposition}
\end{equation}
where $\psi$ is a toroidal potential, $\chi$ is a poloidal potential, and $\hat{\boldsymbol{z}}$ is the vertical unit vector. For each wavevector, the toroidal part is the horizontal motion perpendicular to $\boldsymbol{k}$; it carries all of the vertical vorticity $\omega_z=\hat{\boldsymbol{z}}\bcdot(\bnabla\times\boldsymbol{u})$ and no vertical velocity. The poloidal part consists of the vertical velocity $u_z$ and of the horizontal motion along $\boldsymbol{k}$ that feeds it, which we call longitudinal. The Stokes equations do not couple the two parts.

Taking the curl of \eqref{eq:stokes} removes the pressure and shows that $\omega_z$ is harmonic, so that each toroidal amplitude obeys
\begin{equation}
  \left(\frac{\partial^{2}}{\partial z^{2}}-k^{2}\right)\hat{u}_{\mathrm{T}}(\boldsymbol{k},z)=0.
  \label{eq:toroidal}
\end{equation}
The solution that remains bounded as $z\to\infty$ is a pure exponential, and the energy spectrum of the toroidal component is therefore
\begin{equation}
  E_{\mathrm{T}}(k,\Delta z)=|a_{\mathrm{T}}(k)|^{2}\,\mathrm{e}^{-2k\Delta z}.
  \label{eq:ET}
\end{equation}
The poloidal potential obeys the biharmonic equation, whose decaying solution carries a factor that is linear in the height, $\hat{\chi}=(a_{\mathrm{P}}+b_{\mathrm{P}}\Delta z)\,\mathrm{e}^{-k\Delta z}$. The vertical and longitudinal amplitudes follow as $\hat{u}_z=k^{2}\hat{\chi}$ and $\hat{u}_{\mathrm{L}}=\mathrm{i} k\,\partial\hat{\chi}/\partial z$, and their energy spectra are
\begin{subeqnarray}
  E_{z}(k,\Delta z)&=&k^{4}\,|a_{\mathrm{P}}+b_{\mathrm{P}}\Delta z|^{2}\,\mathrm{e}^{-2k\Delta z},\\[3pt]
  E_{\mathrm{L}}(k,\Delta z)&=&k^{2}\,|b_{\mathrm{P}}-k(a_{\mathrm{P}}+b_{\mathrm{P}}\Delta z)|^{2}\,\mathrm{e}^{-2k\Delta z}.
  \label{eq:EzEL}
\end{subeqnarray}
Throughout, $E(k,\Delta z)$ denotes a one-dimensional spectrum, normalised so its integral over $k$ equals the kinetic energy per unit mass of the corresponding motion on the plane, $\tfrac{1}{2}\langle u^{2}\rangle$. It contains the factor $2\upi k$ that counts the modes of a shell, which we absorb in the coefficients; every spectral exponent quoted below is that of the one-dimensional spectrum.

The coefficients $a_{\mathrm{P}}$, $a_{\mathrm{P}}$ and $b_{\mathrm{P}}$ depend on the wavenumber and on the source, but not on the height. Both laws can therefore be tested without adjustable parameters, since $E_{\mathrm{T}}\,\mathrm{e}^{2k\Delta z}$ must be independent of the height, and $E_{z}\,\mathrm{e}^{2k\Delta z}$ must be a quadratic function of $\Delta z$, so that three planes determine it and every other plane is a prediction. The two components decay at the same rate, $2k$ in energy, for a reason that is unrelated to the carpet. In the absence of inertia, a disturbance of horizontal wavenumber $k$ varies with height on the same scale as in the plane, and is felt only up to a height of order $1/k$.

The ratio $z_0=a_{\mathrm{P}}/b_{\mathrm{P}}$ is the depth below the reference plane at which a mode's vertical velocity extrapolates to zero. It is set by the boundary conditions beneath the swimmer-free region and not by the swimmers; for a layer of thickness $H$ on a rigid wall, matching the poloidal potential that grows from the wall to the decaying one above the layer gives $z_0\approx H/2$ when $kH\ll1$. At heights $\Delta z\gg z_0$ the poloidal spectrum $E_{\mathrm{P}}=E_{z}+E_{\mathrm{L}}$ reduces to a form with a single coefficient,
\begin{equation}
  E_{\mathrm{P}}(k,\Delta z)=k^{2}\,|b_{\mathrm{P}}|^{2}\left[(1-k\Delta z)^{2}+k^{2}\Delta z^{2}\right]\mathrm{e}^{-2k\Delta z}.
  \label{eq:EP}
\end{equation}

\subsection{The band selected by the filter}
\label{sec:band}

The height of observation selects the scale that is observed. Let $\bar{k}=\int kE\,\mathrm{d} k/\int E\,\mathrm{d} k$ be the energy-weighted mean wavenumber of a component and $\ell_{E}=1/\bar{k}$ the corresponding length. Differentiating the toroidal variance $\langle u_{\mathrm{T}}^{2}\rangle=2\int E_{\mathrm{T}}\,\mathrm{d} k$ with $E_{\mathrm{T}}$ given by \eqref{eq:ET} yields
\begin{equation}
  -\frac{\mathrm{d}\ln\langle u_{\mathrm{T}}^{2}\rangle}{\mathrm{d}\ln\Delta z}=2\,\bar{k}_{\mathrm{T}}\,\Delta z.
  \label{eq:identity}
\end{equation}
This identity holds for any input spectrum and relates the local variance decay exponent to the mean wavenumber of the surviving flow.

At a height $\Delta z$, only the modes with $k\lesssim1/\Delta z$ survive. Suppose that the input spectrum $|a_{\mathrm{T}}|^{2}$ rises as $k^{\alpha}$ over that range. The filtered spectrum is then
\begin{equation}
  E_{\mathrm{T}}(k,\Delta z) \propto k^{\alpha}\,\mathrm{e}^{-2k\Delta z} =\, \Delta z^{-\alpha}\,(k\Delta z)^{\alpha}\,\mathrm{e}^{-2k\Delta z},
  \label{eq:collapse}
\end{equation}
so that $\Delta z^\alpha\,E_\mathrm{T}$ is a function of the product $k\Delta z$ alone, with its maximum at $k\Delta z=\alpha/2$. Integrating \eqref{eq:collapse} over $k$ gives
\begin{equation}
  \langle u_{\mathrm{T}}^{2}\rangle\propto\Delta z^{-(\alpha+1)},\qquad \bar{k}_{\mathrm{T}}\,\Delta z=\frac{\alpha+1}{2}.
  \label{eq:toroidalscaling}
\end{equation}
The steeper the input spectrum, the less energy it holds at large scales and the faster the flow decays with height. The same calculation for the poloidal component, with \eqref{eq:EP} and an input $k^{2}|b_{\mathrm{P}}|^{2}\propto k^{\alpha}$, gives the same decay exponent for the variance and a larger mean wavenumber,
\begin{equation}
  \bar{k}_{\mathrm{P}}\,\Delta z=\frac{(\alpha+1)(\alpha^{2}+3\alpha+4)}{2\,(\alpha^{2}+\alpha+2)},
  \label{eq:poloidalscaling}
\end{equation}
because the polynomial prefactor gives more weight to the larger wavenumbers of the surviving band. In both components, the energy-containing length $\ell_{E}$ grows linearly with height, with a coefficient that only depends on $\alpha$. The exponent $\alpha$ is thus the source property that a height measurement can recover.

\subsection{The far field of one swimmer and the limiting exponent}
\label{sec:farfield}

The value that $\alpha$ takes as $k\to0$, which we denote by $\alpha_\infty$, is a property of the far field of one swimmer, because the longest wavelengths in the plane sample each swimmer only from afar. Suppose that the far field of a single swimmer decays with the distance $r$ from it as $r^{-m}$. On a plane at a height $\Delta z$ that is large compared with the swimmer, this field is $\Delta z^{-m}$ times a function of $\boldsymbol{\rho}/\Delta z$, where $\boldsymbol{\rho}$ is the in-plane position relative to the swimmer, and its two-dimensional Fourier amplitude is therefore $\Delta z^{2-m}$ times a function of $\boldsymbol{k}\Delta z$. Since, by \eqref{eq:toroidal}, the height enters the toroidal amplitude only through the factor $\mathrm{e}^{-k\Delta z}$, that amplitude scales as $k^{m-2}$ at small $k$. The energy per mode scales as $k^{2m-4}$ and the one-dimensional spectrum as $k^{2m-3}$, so that for swimmers that radiate independently
\begin{equation}
  \alpha_{\infty}=2m-3 .
  \label{eq:ainf}
\end{equation}
The two algebraic laws of the carpet literature are this statement for two values of $m$. A rigid wall cancels the far field of a horizontal force dipole down to $r^{-3}$, so that $m=3$, $\alpha_{\infty}=3$ and, by \eqref{eq:toroidalscaling}, the variance decays as $z^{-4}$ \citep{guzmanlastra2021}. A free surface leaves the $r^{-2}$ far field of the dipole intact, so that $m=2$, $\alpha_{\infty}=1$ and the variance decays as $z^{-2}$ \citep{aguayo2024}. The more completely the boundary cancels the far field of a swimmer, the less energy the carpet radiates at large scales and the faster its flow decays with height.

\subsection{Transmission across a viscosity jump}
\label{sec:jump}

In carpet~II, the swimmers and the fluid that they stir, of viscosity $\eta_1$, are bounded at a height $H$ above the wall by a flat interface with a second, immiscible fluid of viscosity $\eta_2=\lambda_{\eta}\eta_1$, and the flow is observed in that upper fluid (figure~\ref{fig:models}\textit{b}). Since the toroidal component has no vertical velocity, a flat interface affects it only through the viscosity jump. The tangential velocity and the tangential stress $\eta\,\partial\boldsymbol{u}_{\parallel}/\partial z$ are continuous across it. The response of two semi-infinite fluids to a point force near their interface is classical \citep{aderogba1978b,aderogba1978a,lee1979}; the present geometry adds the wall, and hence a finite thickness of the lower fluid, and requires only the toroidal part. Solving \eqref{eq:toroidal} in both fluids, with no slip at $z=0$, a sheet of in-plane forcing of modal amplitude $F$ at a height $z_s<H$ and decay as $z\to\infty$, gives the amplitude at the interface,
\begin{equation}
  \hat{u}_{\mathrm{T}}(H)=\frac{F\sinh(kz_s)}{\eta_1k}\,T(k),\qquad
  T(k)=\frac{1}{\cosh kH+\lambda_{\eta}\sinh kH}.
  \label{eq:transmission}
\end{equation}
The transmission coefficient $T$ decreases monotonically with $\lambda_{\eta}$. A more viscous upper fluid resists being dragged along, and in the limit $\lambda_{\eta}\to\infty$ it holds the interface at rest as a rigid wall would; a less viscous one approaches a free surface as $\lambda_{\eta}\to0$. The effect depends on the scale. For $kH \ll 1$, the coefficient reduces to $T \simeq 1/(1+\lambda_\eta k H)$, so transmission tends to unity as $k \to 0$ for any $\lambda_\eta$, and the largest scales always cross. The viscosity ratio ceases to matter, however, only where $\lambda_\eta k H \ll 1$; beneath a much more viscous upper fluid the transmission falls to one half at $k H \simeq 1/\lambda_\eta$, a wavelength far longer than the thickness of the layer. Because the source enters \eqref{eq:transmission} only through $F\sinh(kz_s)$ and the flow above the interface decays as \eqref{eq:ET} for every $\lambda_{\eta}$, the toroidal spectra that the same source produces beneath two upper fluids, of viscosity ratios $\lambda_a$ and $\lambda_b$, are in the ratio
\begin{equation}
  \frac{E_{\mathrm{T}}^{(a)}(k,\Delta z)}{E_{\mathrm{T}}^{(b)}(k,\Delta z)}=\left[\frac{T(k;\lambda_a)}{T(k;\lambda_b)}\right]^{2}
  \label{eq:ratio}
\end{equation}
at every height above the interface, with no free parameter. This result assumes a clean interface, across which the tangential stress is continuous.

\section{Two model carpets}
\label{sec:models}

Carpet~I and carpet~II share one geometry (figure~\ref{fig:models}\textit{a},\textit{b}), namely a planar no-slip wall at $z=0$, an incompressible fluid in $z>0$ that obeys the Stokes equations, periodicity in the two horizontal directions with period $L$, and a layer of pusher swimmers held close to the wall, with none in the fluid above. The swimmers have length $\ell$ and aspect ratio 3 in both models, and cover a fraction $\phi$ of the plane. Heights are measured from the top of the swimmer layer, and wavenumbers are quoted as $k\ell$; the smallest wavenumber is $k_{\mathrm{min}}=2\upi/L$. The simulations of the carpets are listed in table~\ref{tab:runs}, grouped by their use.

\begin{table}
  \begin{center}
  \begin{tabular}{llcccc}
      Carpet & Interactions & $L/\ell$ & $N$ & $\phi$ & $\lambda_{\eta}$ \\[3pt]
      \multicolumn{6}{l}{\textit{Dependence on height}} \\
      I-0 & none & 250 & $100\,000$ & 0.379 & --- \\[3pt]
      \multicolumn{6}{l}{\textit{Effect of the interactions}} \\
      I-0 & none & 75 & 9000 & 0.379 & --- \\
      I-H & hydrodynamic & 75 & 9000 & 0.379 & --- \\
      I-S & steric & 75 & 9000 & 0.379 & --- \\
      I-HS & both & 75 & 9000 & 0.379 & --- \\[3pt]
      \multicolumn{6}{l}{\textit{Dense layer beneath an interface}} \\
      II & both & 32 & 2552 & 0.653 & 0.25 \\
      II & both & 32 & 2552 & 0.653 & 1 \\
      II & both & 32 & 2552 & 0.653 & 4 \\
  \end{tabular}
  \caption{Summary of the simulations of the carpets, grouped by their use. The columns give the interactions between swimmers that are included, the side $L$ of the periodic box, the number of swimmers $N$, the area fraction $\phi$ and the viscosity ratio $\lambda_{\eta}$ across the interface of carpet~II. In carpet~I the swimmers are force dipoles of length $\ell=3r_{\mathrm{p}}$ (\S\,\ref{sec:carpetI}), and in carpet~II they are squirmers of length $\ell=24$ lattice units (\S\,\ref{sec:carpetII}).}
  \label{tab:runs}
  \end{center}
\end{table}

\subsection{Carpet~I: force dipoles above a no-slip wall}
\label{sec:carpetI}

Each swimmer of carpet~I is an extensile force dipole. It consists of two regularised Stokeslets of strengths $\pm s\,\hat{\boldsymbol{e}}_i$ \citep{cortez2001,cortez2005}, placed a distance $\ell_d=2r_{\mathrm{p}}$ apart along the in-plane orientation $\hat{\boldsymbol{e}}_i=(\cos\theta_i,\sin\theta_i)$, each with the image system that enforces no slip at the wall \citep{blake1971image,ainley2008}. The body is a spherocylinder of aspect ratio $3$ (i.e.~length $3r_{\mathrm{p}}$ and diameter $r_{\mathrm{p}}$); it enters the dynamics through the steric interactions and the Bretherton factor. The swimmers are confined to the plane $z=r_{\mathrm{p}}$, where they self-propel as active Brownian particles of speed $v_0$, with the following overdamped equations of motion:
\begin{eqnarray}
  \frac{\mathrm{d}\boldsymbol{r}_i}{\mathrm{d} t}&=&v_0\,\hat{\boldsymbol{e}}_i+\boldsymbol{u}_{\parallel}(\boldsymbol{r}_i)+\mu\,\boldsymbol{F}^{s}_i, \label{eq:position}\\[3pt]
  \frac{\mathrm{d}\theta_i}{\mathrm{d} t}&=&\tfrac{1}{2}\omega_z(\boldsymbol{r}_i)+B\left[E_{xy}\cos2\theta_i+\tfrac{1}{2}(E_{yy}-E_{xx})\sin2\theta_i\right]\nonumber\\[3pt]
  &&{}+\mu_r\,T^{s}_i+\sqrt{2D_R}\,\xi_i(t). \label{eq:angle}
\end{eqnarray}
Here $\boldsymbol{u}_{\parallel}$, $\omega_z$ and $E_{ij}$ are the in-plane velocity, the vertical vorticity and the in-plane rate of strain of the flow generated by the other swimmers, $B=0.8$ is the Bretherton factor for aspect ratio 3, $\boldsymbol{F}^{s}_i$ and $T^{s}_i$ are the steric force and torque, with mobilities $\mu$ and $\mu_r$, $D_R$ is the rotational diffusivity and $\xi_i$ is a delta-correlated white noise of zero mean. The flow is evaluated with a spectrally accurate Ewald summation for doubly periodic Stokes flow \citep{lindbo2011stokes,lindbo2011}.

We consider four variants. In carpet~I-0, we remove the flow and steric terms in \eqref{eq:position} and \eqref{eq:angle}, so the swimmers are independent; this matches the established description and serves as our reference for all collective effects. Carpets~I-H and~I-S retain only hydrodynamic and steric interactions, respectively, and carpet~I-HS retains both. In all four, the area fraction is $\phi=n(3+\upi/4)r_{\mathrm{p}}^{2}=0.379$, with $n$ the number density, so that the mean spacing is $a=n^{-1/2}=3.16\,r_{\mathrm{p}}$, and the persistence length of the swimming direction is $30\,\ell$. The dependence on height is studied with carpet~I-0 in a box of side $L=250\,\ell$, on planes that span $1\leq\Delta z/\ell\leq25$ with $\Delta z=z-r_{\mathrm{p}}$; the four variants are compared in a box of side $75\,\ell$, in which the lowest plane lies at $\Delta z=2.5\,\ell$. For $r_{\mathrm{p}}=1$~$\upmu$m in water these parameters correspond to $v_0=20$~$\upmu$m\,s$^{-1}$, $\ell_d=2$~$\upmu$m and $s\approx0.4$~pN, close to the values reported for \textit{Escherichia coli} \citep{drescher2011,schwarzlinek2016}.

\subsection{Carpet~II: resolved squirmers beneath a liquid--liquid interface}
\label{sec:carpetII}

Carpet~II is designed to be what carpet~I is not, namely a layer that is dense enough to organise itself, made of swimmers whose near field, shape and contacts are resolved. Each swimmer is a prolate spheroid of aspect ratio 3 and length $\ell=24$ lattice units, propelled as a squirmer by a prescribed tangential slip on its surface \citep{lighthill1952,blake1971squirmer,theers2016,qi2020}. The ratio of the first two squirming modes, $\beta=-5$, makes it a strong pusher. We simulate the suspension with the lattice-Boltzmann method \citep{ladd1994a,ladd1994b,dunweg2009}, as implemented in the code Ludwig \citep{desplat2001,ludwig2024} and extended with the two interface modules described below; we treat the excluded volume of the spheroids exactly \citep{perram1985}. The area fraction is $\phi=0.653$, and the periodic box has side $L=32\,\ell$. A confining potential keeps the swimmers below the plane $z=H=15$ lattice units, within two swimmer widths of the wall, so they form a monolayer. The fluid is athermal, and all motion originates in the active slip. Dense suspensions of elongated pushers of this kind develop active turbulence when they are confined between two walls \citep{qi2022,zantop2022}; here the layer is bounded above by a second fluid instead.

Swimmers accumulate at fluid--fluid interfaces as well as at solid boundaries \citep{lopez2014,malgaretti2016,desai2020,carrillo2025,valenzuela2026}, and dense bacterial monolayers at an air--water interface develop active turbulence \citep{yin2026}. In carpet~II, the plane $z=H$ is a flat interface between the fluid containing the swimmers, with viscosity $\eta_1$, and an upper fluid with viscosity $\eta_2=\lambda_{\eta}\eta_1$, with $\lambda_{\eta}=0.25$, 1, and 4. The interface does not deform, and capillary and Marangoni stresses are not represented. The viscosity changes across one lattice spacing, and a momentum sink sets the vertical velocity to zero on the interfacial plane, while the tangential flow crosses it subject only to the viscosity jump. The flow is analysed on planes that span $0.08\leq\Delta z/\ell\leq2.3$, with $\Delta z$ measured from the interfacial plane.

Two features of this interface, as realised, limit what can be inferred from it. First, the swimmers are pressed against the interface, their surfaces lying within about one lattice unit of $H$, so that it is loaded by a dense layer of no-slip bodies and is not the clean interface assumed in \S\,\ref{sec:jump}; the consequences are quantified in \S\,\ref{sec:interface}. Second, cancelling $u_z$ on a single plane is weaker than preventing any flux across it. The length $z_0$ of \S\,\ref{sec:laws}, obtained from the ratio $E_{z}/E_{\mathrm{L}}$ on single planes, is about ten lattice units for carpet~II, so that the vertical motion above the squirmers extrapolates to zero inside the swimmer layer and not at the interface; for carpet~I it is $0.53$--$0.58\,r_{\mathrm{p}}$, close to the $h/2=0.50\,r_{\mathrm{p}}$ expected above a rigid wall. The reduced form \eqref{eq:EP} therefore does not apply to carpet~II over the heights that we resolve, and our quantitative analysis of that carpet relies on the toroidal component, which is insensitive to this condition.

\subsection{Spectra and their resolution}
\label{sec:spectra}

On each horizontal plane we Fourier-transform the velocity, split it into its toroidal, longitudinal and vertical parts, and average the squared amplitudes over the direction of $\boldsymbol{k}$ in shells of width $k_{\mathrm{min}}$ and over snapshots of the statistically steady state. This gives the spectra $E_{\mathrm{T}}$, $E_{\mathrm{L}}$ and $E_{z}$ of \S\,\ref{sec:laws}, the poloidal spectrum $E_{\mathrm{P}}=E_{\mathrm{L}}+E_{z}$ and the in-plane spectrum $E_{\parallel}=E_{\mathrm{T}}+E_{\mathrm{L}}$, which is the part of the flow that a flat interface transmits. The number of modes in a shell is proportional to its radius, and in the box of side $75\ell$ it grows from $8$ in the first shell to about $300$ at $k\ell=4$.

Three limits bound the wavenumbers and heights that we use. First, the velocity planes are stored with finite numerical precision, so a shell can be followed only over heights where its energy exceeds the corresponding floor; the shells usable at a given height form the resolved band. Second, the periodic box bounds that band from below, and it is itself part of the measurement, because it removes the wavelengths longer than $L$ that the filter would otherwise retain; heights at which the surviving band reaches $k_{\mathrm{min}}$ are excluded, and so are the two shells nearest $k_{\mathrm{min}}$ in carpet~II, whose band begins at $k\ell=0.63$. Third, the spatial resolution bounds the band from above, through the grid on which the planes are sampled in carpet~I, and the lattice in carpet~II, for which we obtain the bound from the data in \S\,\ref{sec:twolaws}. We make quantitative statements only below it, $k\ell=4.1$ for $\lambda_{\eta}=4$. In addition, the velocity in the plane of the carpet is dominated by the near field of individual swimmers, and the fields shown for that plane are scaled to be within one swimmer length of the swimmers. Unless stated otherwise, the results for carpet~I refer to the non-interacting variant~I-0 and those for carpet~II to the run with $\lambda_{\eta}=4$, the studied case closest to rigid confinement.

\section{Verification of the filter}
\label{sec:filter}

The two carpets divide their energy between the two components in opposite ways. One swimmer length above the dipole carpet, 85\,\% of the energy is poloidal. Just above the interface of carpet~II, 89\,\% of the energy is toroidal. We can still test both laws of \S\,\ref{sec:laws} in both models. We test them first mode by mode and then across the spectrum.

\subsection{The two decay laws}
\label{sec:twolaws}

\begin{figure}
  \centerline{\includegraphics{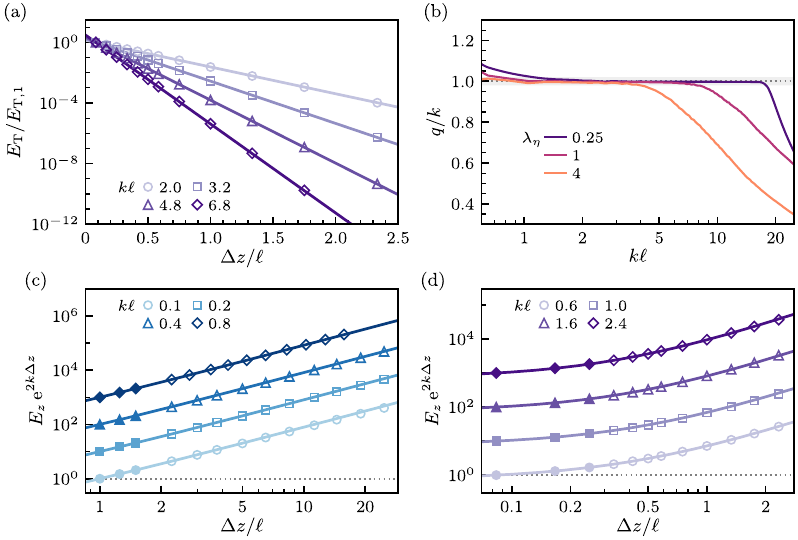}}
  \caption{The two decay laws. (\textit{a}) Energy $E_{\mathrm{T}}$ of four toroidal modes of carpet~II with $\lambda_{\eta}=0.25$ against the height, normalised by its value $E_{\mathrm{T},1}=E_{\mathrm{T}}(k,\Delta z_1)$ on the first plane above the interface, $\Delta z_1=0.08\,\ell$ (symbols), and the law \eqref{eq:ET}, $\mathrm{e}^{-2k(\Delta z-\Delta z_1)}$ (lines). (\textit{b}) Decay rate $q$ of \eqref{eq:q} between $\Delta z_a=0.08\,\ell$ and $\Delta z_b=\ell$, divided by the wavenumber, for the three viscosity ratios of carpet~II; the dotted line is $q=k$ and the shading marks $0.98<q/k<1.02$. (\textit{c}) Vertical energy compensated for the exponential decay, for four wavenumbers of carpet~I-0. Each curve is normalised by its value on the lowest plane and artificially displaced by one decade from the previous one. The filled symbols are the three lowest planes, which determine the quadratic of (\ref{eq:EzEL}\textit{a}) (lines); the open symbols are measurements on higher planes, which the lines predict. The dotted line is the constant that a pure exponential would give for the lowest curve. (\textit{d}) As (\textit{c}), for carpet~II with $\lambda_{\eta}=4$.}
  \label{fig:laws}
\end{figure}

The flow above carpet~II gives the strictest test of the toroidal law \eqref{eq:ET}. Figure~\ref{fig:laws}(\textit{a}) shows the energy of four toroidal modes on the planes above the interface for $\lambda_{\eta}=0.25$, the run in which the lattice resolves the largest wavenumbers. Remarkably, each mode follows $\mathrm{e}^{-2k\Delta z}$ over eleven decades of energy, with no adjustable parameter. The same law can also be tested through the decay rate between two planes at heights $\Delta z_a<\Delta z_b$,
\begin{equation}
  q=\frac{1}{2(\Delta z_b-\Delta z_a)}\ln\frac{E_{\mathrm{T}}(k,\Delta z_a)}{E_{\mathrm{T}}(k,\Delta z_b)},
  \label{eq:q}
\end{equation}
which must be equal to the wavenumber for any shape of the spectrum. We compute $q$ between the first plane above the interface and the plane one swimmer length above it. Over the shells of the band $0.63<k\ell<4.1$, the mean and standard deviation of $q/k$ are $1.00\pm0.01$ for $\lambda_{\eta}=1$, $0.99\pm0.01$ for $\lambda_{\eta}=4$ and $1.02\pm0.02$ for $\lambda_{\eta}=0.25$ (figure~\ref{fig:laws}\textit{b}).

At larger wavenumbers, the three cases no longer agree. Those with $\lambda_{\eta}=4$ and 1 depart from $q=k$ beyond $k\ell\approx4$ and 8, respectively, where their modes decay more slowly than predicted. In contrast, the case with $\lambda_{\eta}=0.25$ follows the law up to $k\ell\approx18$, where the energy on the upper plane reaches the floor set by numerical precision. Since the decay of a source-free Stokes mode cannot depend on viscosity, we attribute the deviation in the first two cases to the lattice, and we use it to define the bound in \S\,\ref{sec:spectra}.

The poloidal law (\ref{eq:EzEL}\textit{a}) states that $E_{z}\,\mathrm{e}^{2k\Delta z}$ is a quadratic function of the height. We determine the quadratic from the three lowest planes, so the measurements on all the other planes are predictions (figure~\ref{fig:laws}\textit{c},\textit{d}). The other planes go up to 16 times the height of the third plane in carpet~I, and up to nine times in carpet~II. Over the resolved shells, the median error of the prediction is below one per cent in both carpets. A pure exponential would give a constant instead. At the top of the stack of planes, the measurements are several hundred times larger than this constant in carpet~I and about 30 times larger in carpet~II. In carpet~I, the flow is a sum of exact Stokes solutions, and the agreement tests the numerical method. In carpet~II the lattice-Boltzmann flow contains no information about the analytical solution. In addition, the vertical motion goes to zero inside the swimmer layer, not at the reference plane (\S\,\ref{sec:carpetII}), so both prefactor coefficients contribute. The test is therefore not trivial, and the law holds.

A final test uses all the wavenumbers at once and assumes nothing about the shape of the spectrum. The three lowest planes determine the coefficients of every wavenumber, and the sum over wavenumbers then predicts the velocity variance at every greater height to within a few per cent. This prediction holds over three and a half decades of energy in carpet~I and one and a half in carpet~II.

\subsection{The filter across the spectrum and in the flow}
\label{sec:acrossspectrum}

\begin{figure}
  \centerline{\includegraphics{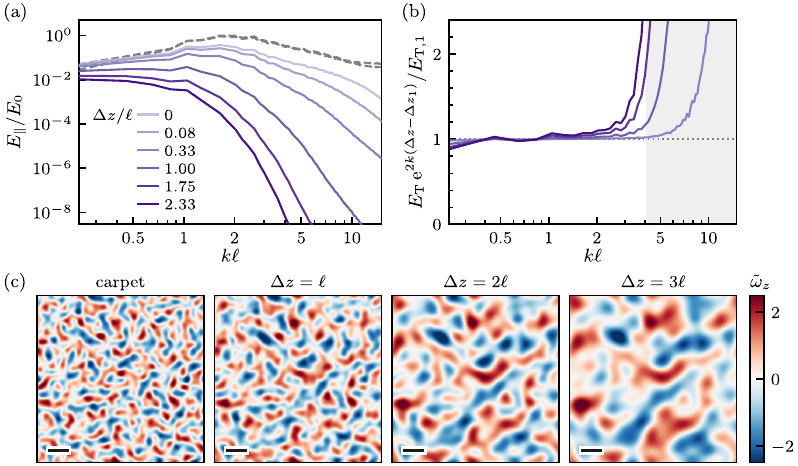}}
  \caption{The filter in the spectrum and in the flow. (\textit{a}) In-plane spectrum $E_{\parallel}$ of carpet~II with $\lambda_{\eta}=4$ on two planes inside the swimmer layer (dashed lines), at the interface ($\Delta z=0$) and on five planes above it, normalised by the maximum $E_0$ of the spectrum inside the layer. (\textit{b}) Toroidal spectra of the same run on the four highest planes of (\textit{a}), compensated for the propagation from the first plane above the interface, $\Delta z_1=0.08\,\ell$, and divided by the spectrum on that plane, $E_{\mathrm{T},1}=E_{\mathrm{T}}(k,\Delta z_1)$; the law \eqref{eq:ET} gives unity (dotted line), and the shading marks the wavenumbers beyond the lattice bound. (\textit{c}) Vertical vorticity $\tilde{\omega}_z$ of carpet~II, each plane being divided by its root-mean-square value, in the plane of the swimmers (`carpet' $\Delta z=-0.33\,\ell$) and at three heights above the layer. Each map is one snapshot of $32\,\ell\times32\,\ell$; the scale bars are $4\,\ell$ long. The time evolution of these maps, together with the in-plane velocity, is shown in supplementary movie~1.}
  \label{fig:spectrum}
\end{figure}

Because each mode decays at a rate set by its own wavenumber, the filter does not attenuate the spectrum uniformly. Instead, it cuts the spectrum from the large-wavenumber side, and the cut-off moves to smaller wavenumbers as the height increases (figure~\ref{fig:spectrum}\textit{a}). When the energy of each toroidal mode is multiplied by $\mathrm{e}^{2k\Delta z}$, the spectra on the planes above carpet~II collapse onto that of the plane just above the interface for $0.63<k\ell<2.2$ (figure~\ref{fig:spectrum}\textit{b}). Closer to the lattice bound, where the decay rate is slightly too low (figure~\ref{fig:laws}\textit{b}), the multiplication amplifies this small deficit exponentially, and the highest planes depart from the collapse first.

Figure~\ref{fig:spectrum}(\textit{c}) shows the same process in the flow itself, above carpet~II. One swimmer length above the layer, the vorticity still shows the squirmers' vortices, whereas at three swimmer lengths only structures several swimmer lengths wide remain. The vortex scale of the layer is lost first. Just above the interface, the energy-containing wavelength matches the spectral maximum of the layer, and two swimmer lengths higher it has doubled. The flow above the layer is therefore a band-limited image of it. The same transformation applies to a superposition of independent dipoles and to the collectively organised squirmers; the two differ in the spectrum that enters the filter.

\section{One exponent sets the height dependence}
\label{sec:exponent}

According to \S\,\ref{sec:band}, once the decay laws are known, the remaining height dependence is contained in the exponent $\alpha$ of the input spectrum. We measure $\alpha$ by undoing the propagation. By \eqref{eq:ET}, the product $E_{\mathrm{T}}\,\mathrm{e}^{2k\Delta z}$ is the input spectrum $|a_{\mathrm{T}}|^{2}$ at any height, and $\alpha$ is its logarithmic slope at small wavenumber. For carpet~I-0, we obtain $\alpha=2.80$, slightly below the limiting value $\alpha_{\infty}=3$ given by \eqref{eq:ainf} for a dipole above a rigid wall. For comparison, the flow of a single dipole with its image, computed with the same solver, gives $2.98$, $2.87$ and $3.11$ when its spectrum is propagated back from three different heights (appendix~\ref{app:formfactors}).

\begin{figure}
  \centerline{\includegraphics{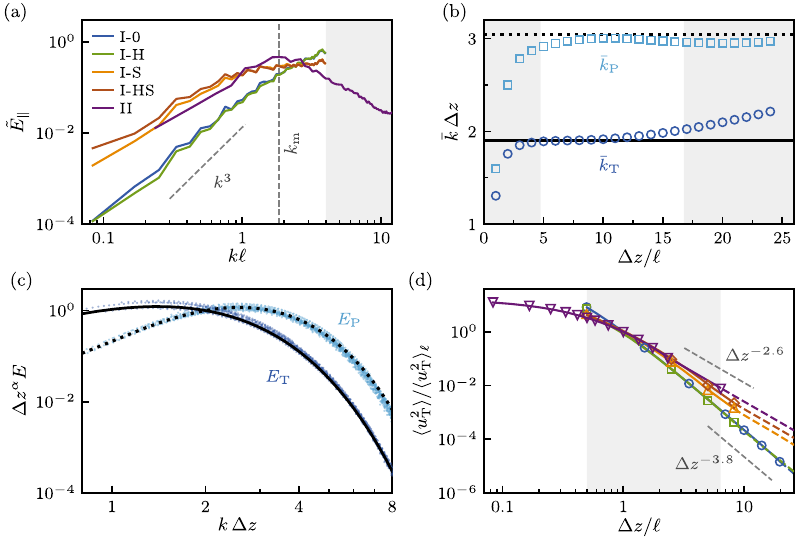}}
  \caption{One exponent sets the height dependence. (\textit{a}) In-plane spectra $\tilde{E}_{\parallel}$ radiated by the five carpets in the plane of their swimmers, each normalised to unit area over $0<k\ell\leq4$. For the variants of carpet~I the spectrum is obtained from the plane at $\Delta z=2.5\,\ell$ with the source-free propagator, which is reliable up to $k\ell\approx4$ (shading beyond); for carpet~II it is the spectrum on a plane inside the layer, for $\lambda_{\eta}=4$. The dashed segment has the limiting slope $\alpha_{\infty}=3$, and the vertical dashed line marks the maximum $k_{\mathrm{m}}$ of the carpet~II spectrum. (\textit{b}) Mean wavenumber of the toroidal (circles) and poloidal (squares) components of carpet~I-0, multiplied by the height. The lines are the predictions \eqref{eq:toroidalscaling} (solid) and \eqref{eq:poloidalscaling} (dotted) for $\alpha=2.80$, and the shading marks the heights at which the grid (left) or the box (right) limits the surviving band. (\textit{c}) Toroidal and poloidal spectra of carpet~I-0 on the 49 planes of the unshaded range of (\textit{b}), multiplied by $\Delta z^{\alpha}$ and plotted against $k\Delta z$; each component is rescaled by a single constant to unity at $k\Delta z=2$. The lines are $x^{\alpha}\mathrm{e}^{-2x}$ (solid) and $x^{\alpha}[(1-x)^{2}+x^{2}]\,\mathrm{e}^{-2x}$ (dotted), with $x=k\Delta z$. (\textit{d}) Toroidal variance of the five carpets against the height, normalised by its value at $\Delta z=\ell$, with the colours of (\textit{a}). Symbols are measurements: circles for I-0, squares for I-H, triangles for I-S, diamonds for I-HS and inverted triangles for II. Solid lines are the sums over the shells of the measured amplitudes propagated with \eqref{eq:ET}; dashed lines continue them above the height at which the box limits the surviving band, with the input spectrum extended below $k_{\mathrm{min}}$ as $k^{\alpha}$. The grey dashed segments have slopes $-(\alpha+1)$ for the steepest and flattest input spectra, $-3.8$ for carpet~I-0 and $-2.6$ for carpet~II, and the shading marks the heights at which both carpet~I and carpet~II are measured.}
  \label{fig:exponent}
\end{figure}

Figure~\ref{fig:exponent}(\textit{a}) compares the in-plane spectra that the five carpets radiate in the plane of their swimmers. The spectra of carpets~I-0 and~I-H rise steeply at small wavenumber, although somewhat more slowly than the limiting $k^{3}$, whereas those of the two variants with steric interactions are flatter and have more of their energy at large scales. The carpet~II spectrum has a broad maximum at $k_{\mathrm{m}}\ell=1.8$. Table~\ref{tab:inputs} lists the exponents $\alpha$ of the toroidal input spectra. We explain their differences in \S\,\ref{sec:source}, and here we consider their consequences. We measure the exponent of carpet~II above the interface, not on the layer spectrum shown in the figure, a point we return to at the end of this section.

Once $\alpha$ is measured, the predictions of \S\,\ref{sec:band} contain no adjustable parameter. For $\alpha=2.80$, \eqref{eq:toroidalscaling} and \eqref{eq:poloidalscaling} give $\bar{k}_{\mathrm{T}}\Delta z=1.90$ and $\bar{k}_{\mathrm{P}}\Delta z=3.04$, respectively. The measured products average $1.94$ and $2.98$ over the heights at which neither the grid nor the box limits the surviving band, $4.75\leq\Delta z/\ell\leq16.75$ (figure~\ref{fig:exponent}\textit{b}).

The energy-containing length therefore grows linearly with height. For the full flow above the dipole carpet, which is mostly poloidal, $\ell_{E}=0.34\,\Delta z$. For example, $30$~$\upmu$m above a bacterial monolayer, the energy-containing wavelength $2\upi\ell_{E}$ is $64$~$\upmu$m, and it doubles when the height doubles. This is the spectral origin of the linear growth of the correlation length reported above active carpets \citep{mathijssen2018}. The filter sets the growth, and the source sets only its coefficient. The scale observed in the swimmer-free fluid is therefore fixed by geometry, namely by the height of observation, in the same way that the confinement height fixes the vortex size of bulk bacterial turbulence \citep{perezestay2026}, although here the mechanism is purely passive.

Because the filter depends on $k$ and $\Delta z$ only through their product, the spectra measured at different heights collapse when $\Delta z^{\alpha}E$ is plotted as a function of $k\Delta z$ (figure~\ref{fig:exponent}\textit{c}). The toroidal spectra follow the function $x^{\alpha}\mathrm{e}^{-2x}$ of \eqref{eq:collapse}, with $x=k\Delta z$, over a decade in $x$ and four decades in energy. The poloidal spectra follow the corresponding function from \eqref{eq:EP}, which contains the additional polynomial factor.

The velocity variance decays algebraically, with the exponent $\alpha+1$. Figure~\ref{fig:exponent}(\textit{d}) shows the toroidal variance of the five carpets. For each carpet, we propagate the amplitude measured in each shell using \eqref{eq:ET} and sum over the shells; this sum reproduces the measured variance. Above the height at which the surviving band reaches the box's smallest wavenumber, we continue the curves by extending the input spectrum below $k_{\mathrm{min}}$ as $k^{\alpha}$. The curves then approach $\Delta z^{-(\alpha+1)}$, with exponents between $3.8$ for carpet~I-0 and $2.6$ for carpet~II. A flatter input spectrum thus keeps more of its energy as the height increases. Five swimmer lengths above the layer, the toroidal energy, as a fraction of its value at $\Delta z=\ell$, is two to four times larger for carpet~I variants with steric interactions than for those without.

For carpet~I-0 the local slope of the curve averages $-3.83$ between $5\,\ell$ and $15\,\ell$, to be compared with $-(\alpha+1)=-3.80$. By the identity \eqref{eq:identity}, this local slope is $-2\bar{k}_{\mathrm{T}}\Delta z$. It drifts slowly toward the slope of the $z^{-4}$ law of a point dipole (appendix~\ref{app:formfactors}), because the filter selects smaller and smaller wavenumbers, where the exponent approaches $\alpha_{\infty}$. The same exponent fixes other properties of the flow above the carpet. For example, the ratio of the toroidal enstrophy to the toroidal energy is $\langle\omega_z^{2}\rangle/\langle u_{\mathrm{T}}^{2}\rangle=(\alpha+1)(\alpha+2)/(4\Delta z^{2})$, a relation that carpet~I-0 follows closely.

The planes analysed above carpet~II end $2.3\,\ell$ above the interface, before these asymptotic regimes are reached, and their exponent, $\alpha=1.6\pm0.3$, is based on the few wavenumbers below the spectral maximum. This exponent is measured on the planes above the interface, in the flow that has crossed it, and it therefore includes the transmission \eqref{eq:transmission} and depends on the viscosity ratio. Inside the layer, the toroidal spectrum rises over the same wavenumbers with an exponent of about $2.3$ in the three runs. Above the interface, the exponents for $\lambda_{\eta}=1$ and $\lambda_{\eta}=0.25$ exceed that of the run with $\lambda_{\eta}=4$ by about $0.4$ and $0.9$, respectively. For a clean interface, \eqref{eq:ratio} gives $0.55$ and $0.9$.

The value $1.6$ is not a limiting value either. By \eqref{eq:transmission}, the amplitude that a point force transmits to the interface tends to $Fz_s/\eta_1$ as $k\to0$. This limit does not depend on the viscosity ratio and matches the result above a rigid wall alone. At the longest wavelengths, the interface is thus transparent, and the limiting exponent matches that for swimmers above a rigid wall, $\alpha_{\infty}=3$ for a horizontal dipole (\S\,\ref{sec:farfield}). The variance of carpet~II follows the propagated amplitudes, but the algebraic regime appears only in the extrapolation, which assumes the measured exponent holds below the box's smallest wavenumber. The slope $-2.6$ drawn in figure~\ref{fig:exponent}(\textit{d}) therefore illustrates only that exponent and should not be read as an asymptote.

\section{What the source contributes}
\label{sec:source}

Since the propagator is the same for every carpet, the differences between carpets lie in the spectrum it receives. This spectrum depends on the flow of one swimmer, the swimmers' positions, and their orientations relative to one another. In this section we separate these three contributions.

\subsection{A test of incoherent superposition}
\label{sec:superposition}

Let $\hat{g}(\boldsymbol{k},\Delta z)$ be the in-plane Fourier transform of the flow of one swimmer in the geometry of its carpet (appendix~\ref{app:formfactors}), and let
\begin{equation}
  S(k)=\frac{1}{N}\left\langle\Bigl|\sum_{i=1}^{N}\mathrm{e}^{-\mathrm{i}\boldsymbol{k}\bcdot\boldsymbol{r}_i}\Bigr|^{2}\right\rangle
  \label{eq:S}
\end{equation}
be the structure factor of the positions $\boldsymbol{r}_i$ of the $N$ swimmers. It equals unity for uncorrelated positions, is larger than unity at small $k$ for a clustered layer, and is smaller than unity for a layer in which density fluctuations are reduced. If the orientations of the swimmers are independent of one another and of the positions, the spectrum of the carpet is
\begin{equation}
  E(k,\Delta z)=N\langle|\hat{g}|^{2}\rangle+N|\langle\hat{g}\rangle|^{2}\,[S(k)-1],
  \label{eq:incoherent}
\end{equation}
where the angle brackets around $\hat{g}$ denote an average over the orientation of the swimmer. The second term represents interference between different swimmers, and it involves only the part of one swimmer's flow that does not depend on its orientation. For a pusher above a wall, this part is an in-plane outflow supplied by fluid from above, whereas the part that does depend on the orientation cancels between neighbours with random orientations.

We use two ratios. The first is the bare ratio $E/N\langle|\hat{g}|^{2}\rangle$, which compares the carpet with the same number of independent swimmers at uncorrelated positions. Since $0\leq|\langle\hat{g}\rangle|^{2}\leq\langle|\hat{g}|^{2}\rangle$, the bare ratio of any incoherent superposition lies between $1$ and $S$. The second is the superposition ratio
\begin{equation}
  R(k,\Delta z)\equiv\frac{E(k,\Delta z)}{N\langle|\hat{g}(k,\Delta z)|^{2}\rangle\,S(k)}
  \label{eq:R}
\end{equation}
which is the bare ratio divided by the structure factor of the positions. For an incoherent superposition, $R$ lies between $1/S$ and $1$. The structure factor describes the whole effect of the arrangement only if the flow of a swimmer does not depend on its orientation. A value of $R$ outside the interval between $1$ and $1/S$ requires coherence, that is, orientations correlated over some distance, so that swimmers within that distance radiate in phase. When a single number is given for either ratio, it is the ratio of the energies integrated over the resolved band.

\subsection{The dipole carpet: interactions act through the arrangement}
\label{sec:arrangement}

\begin{figure}
  \centerline{\includegraphics{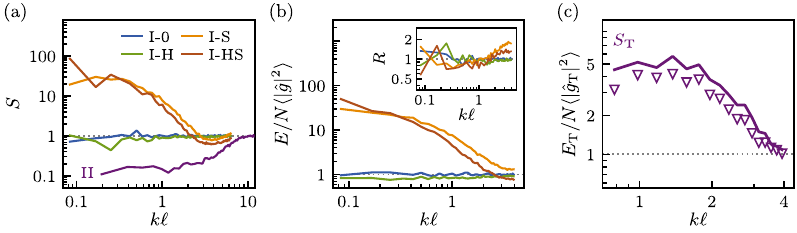}}
  \caption{What the source contributes. (\textit{a}) Structure factor of the swimmer positions for the four variants of carpet~I and for carpet~II ($\lambda_{\eta}=4$); the dotted line marks unity, the value for uncorrelated positions, here and in the other panels. (\textit{b}) Bare ratio $E/N\langle|\hat{g}|^{2}\rangle$ for the four variants of carpet~I at $\Delta z=2.5\,\ell$. Inset: superposition ratio $R$ of \eqref{eq:R} for the same data. (\textit{c}) Bare ratio of the toroidal component of carpet~II just above the interface, $\Delta z=0.08\,\ell$, over the resolved band (symbols), with the form factor rescaled to the swimmers' height in the carpet (appendix~\ref{app:formfactors}). The line is the coherent sum $S_{\mathrm{T}}$ of \eqref{eq:ST}, evaluated from the measured positions and orientations; for this component, an incoherent superposition gives unity regardless of the swimmers' arrangement. Colours as in (\textit{a}).}
  \label{fig:source}
\end{figure}

Carpet~I-0 is, by construction, a set of independent swimmers at uncorrelated positions, for which \eqref{eq:incoherent} reduces to $E=N\langle|\hat{g}|^{2}\rangle$. The measured spectrum agrees with this prediction at every height, shell by shell over the resolved band below $k\ell=4$, and the structure factor is $S(k\to0)=1.02\pm0.04$ (figure~\ref{fig:source}\textit{a}). The differences from the prediction are largest in the longest-wavelength shells, which contain the fewest modes, and they are statistical. The bare ratio of carpet~I-0 approaches unity as the number of modes grows, and its root-mean-square difference from unity decreases by about a factor of five from the first three shells to the top of the band (figure~\ref{fig:source}\textit{b}). The ratio $R$ has more scatter at long wavelengths because the structure factor it is divided by is measured on the same few modes (figure~\ref{fig:source}\textit{b}, inset).

The interactions change the swimmers' positions. Hydrodynamic coupling spreads them more evenly than in a random arrangement and lowers $S(k\to0)$ to $0.75\pm0.04$. A layer with weaker density fluctuations radiates less at long wavelengths, and we find that the spectrum amplitude decreases by about one fifth at every height, without changing shape. This deficit follows $S(k)$ mode by mode, and dividing by $S$ brings $R$ back to unity (figure~\ref{fig:source}\textit{b} and its inset).

Steric interactions have the opposite effect. They pack the swimmers into clusters, with $S(k\to0)=22\pm4$ whether hydrodynamic interactions are present, and a cluster radiates at its own scale as a single large source. The bare ratio then rises well above unity and increases further with height, because the clusters add energy at the large scales the filter keeps. The structure factor accounts for this excess. Over the four variants and all heights, the band-integrated $R$ remains between $0.75$ and $1.06$, inside the interval allowed for an incoherent superposition. In contrast, the band-integrated bare ratio varies by a factor of ten between the hydrodynamic variant and the steric ones on the lowest plane (table~\ref{tab:inputs}), and by a factor of 52 at the top of the stack.

One effect remains after this division, visible in the inset of figure~\ref{fig:source}(\textit{b}). For $k\ell\gtrsim2$, the ratio $R$ of the two steric variants rises above unity, to $1.8$ in carpet~I-S and $1.3$ in carpet~I-HS. The structure factor corrects only for the correlations between positions. The swimmers are elongated, and steric contact also aligns neighbours within a cluster. At wavelengths shorter than a cluster, this local nematic order adds a coherent contribution to the toroidal component. That component, however, has a tenth of the energy on the lowest plane and less above it, and the scales involved are the first that the filter removes. The effect is also much smaller than in carpet~II (\S\,\ref{sec:coherent}), where the toroidal component, which has most of the energy, exceeds the incoherent prediction by a factor of $2.6$ over the whole band.

We conclude that the interactions act on the flow above the carpet through the swimmers' arrangement. This has a direct consequence for the exponent $\alpha$. Since $R\approx1$, the carpet radiates the spectrum of one swimmer multiplied by the structure factor of the positions, and the exponent measured above the carpet is the sum of the exponent of one swimmer and the logarithmic slope of $S(k)$ at long wavelength. Clustering lowers $\alpha$ from $2.7$ to below 2 (table~\ref{tab:inputs}), and subtracting the slope of $S(k)$ brings the four variants back to $2.83\pm0.20$. The measured exponent thus consists of a single-swimmer term, fixed by the image system, and a correlation term that belongs to the layer; only the latter responds to interactions between swimmers.

The fact that interactions only rearrange the swimmers has a geometrical origin. The image system turns each dipole into a multipole that decays faster, and confining the swimmers to a plane moves the pusher instability to the smallest available scale \citep{skultety2024}. \citet{bardfalvy2024} showed that this restriction of the swimmers' motion, rather than hydrodynamic screening by the walls, dictates the collective state of a sheet of pushers.

\begin{table}
  \begin{center}
  \begin{tabular}{lccccc}
      Carpet & I-0 & I-H & I-S & I-HS & II \\[3pt]
      $\alpha$ & 2.73 & 2.70 & 1.96 & 1.78 & $1.6\pm0.3$ \\
      $S(k\to0)$ & 1.02 & 0.75 & 22 & 21 & 0.15 \\
      $E/N\langle|\hat{g}|^{2}\rangle$ & 1.01 & 0.84 & 8.2 & 5.8 & 2.6 \\
      $R$ & 1.01 & 0.95 & 0.94 & 0.81 & -- \\
  \end{tabular}
  \caption{Properties of the spectrum radiated by the four variants of carpet~I and by carpet~II ($\lambda_{\eta}=4$). The exponent $\alpha$ of the input spectrum is measured over the shells from $3k_{\mathrm{min}}$ to $12k_{\mathrm{min}}$ for carpet~I, in the box of side $75\,\ell$ and with a bootstrap uncertainty of about $0.23$, and over the shells below the spectral maximum for carpet~II, on the toroidal spectrum above the interface; in the box of side $250\,\ell$, carpet~I-0 gives $2.80$ (\S\,\ref{sec:exponent}). The structure factor $S(k\to0)$ is an average over the longest-wavelength shells, weighted by their number of modes. The last two rows are the band-integrated ratios of \S\,\ref{sec:superposition} on the lowest plane of each stack, $\Delta z=2.5\,\ell$ for carpet~I and $\Delta z=0.08\,\ell$ for carpet~II; for carpet~II the bare ratio refers to the toroidal component and includes the correction for the height of the isolated swimmer (appendix~\ref{app:formfactors}), and $R$ is not given: for that component an incoherent superposition has a bare ratio of unity whatever the structure factor (\S\,\ref{sec:coherent}).}
  \label{tab:inputs}
  \end{center}
\end{table}

\subsection{The squirmer carpet: coherent emission}
\label{sec:coherent}

The flow of carpet~II is of a different nature. It organises into vortices several swimmer lengths wide and resembles the active turbulence of dense suspensions (figure~\ref{fig:models}\textit{d},\textit{f}), in which the flow organises into vortices and jets much larger than a single cell \citep{wensink2012,dunkel2013,alert2022}. Their size was long taken to be an intrinsic mesoscale, but recent experiments show that in dilute bacterial suspensions it is set by the confinement \citep{perezestay2026}. We have simulated carpet~II at a single layer thickness and box size, and therefore cannot tell whether its spectral maximum $k_{\mathrm{m}}$ is intrinsic or imposed by the geometry. The analysis that follows does not depend on this distinction. In the plane of the swimmers, the root-mean-square velocity of the fluid exceeds the mean swimming speed, $u_{\mathrm{rms}}/\langle|\boldsymbol{v}|\rangle=1.44$, so that a swimmer is carried by the flow of its neighbours faster than it propels itself. The in-plane spectrum of the layer has a broad maximum at $k_{\mathrm{m}}\ell=1.8$ (figure~\ref{fig:exponent}\textit{a}), which corresponds to a wavelength of about $3.5\,\ell$, and a square of this side contains about thirty swimmers. The swimmers' positions are anticorrelated, with $S(k\to0)=0.15$ (figure~\ref{fig:source}\textit{a}), the opposite of the clustering that steric interactions produce in carpet~I. Particle-resolved simulations of squirmers confined between two walls reach comparable states \citep{qi2022,zantop2022}, and bacteria at an air--water interface develop vortices whose size is set by the coupling with the fluid beneath them \citep{yin2026}. Carpet~II sits between these two situations, with a wall below the swimmers and a fluid above them, and we now ask how its collective state shapes the flow it sends into that fluid.

We apply the test of \S\,\ref{sec:superposition} to the toroidal component, using the form factor of a single squirmer simulated alone beneath the same interface (appendix~\ref{app:formfactors}). For this component the test does not involve the arrangement of the swimmers. The toroidal field of a swimmer changes sign when its axis is reflected in the vertical plane that contains the wavevector, so that its average over orientations vanishes, $\langle\hat{g}_{\mathrm{T}}\rangle=0$, and \eqref{eq:incoherent} reduces to $E_{\mathrm{T}}=N\langle|\hat{g}_{\mathrm{T}}|^{2}\rangle$ for any structure factor. The bare ratio of an incoherent superposition is then unity. Surprisingly, the carpet does not satisfy this prediction (figure~\ref{fig:source}\textit{c}). Just above the interface, the toroidal energy over the resolved band is $2.6$ times that of $N$ independent swimmers, an excess that no arrangement of the positions can produce while the orientations remain independent.

Orientational order can produce this excess. Equation~\eqref{eq:incoherent} assumes uncorrelated orientations, whereas swimmers that are aligned with one another radiate in phase. The sign of the axis does not matter here, because the far field of a force dipole is the same for either sign. At wavelengths longer than the distance over which the swimmers remain aligned, each aligned group radiates as a single source. This coherence can be computed from the carpet configuration. The orientation of a swimmer enters its toroidal field through the factor $\sin2(\theta-\varphi_{\boldsymbol{k}})$, where $\theta$ is the in-plane angle of its axis and $\varphi_{\boldsymbol{k}}$ that of the wavevector. This factor omits a polar term, which has about one tenth of the toroidal power of an isolated squirmer. The toroidal spectrum of a linear superposition of $N$ such swimmers, coherent or not, is therefore
\begin{equation}
  E_{\mathrm{T}}=N\langle|\hat{g}_{\mathrm{T}}|^{2}\rangle\,S_{\mathrm{T}}(k),\qquad
  S_{\mathrm{T}}(k)=\frac{2}{N}\Bigl|\sum_{i=1}^{N}\sin2(\theta_i-\varphi_{\boldsymbol{k}})\,\mathrm{e}^{-\mathrm{i}\boldsymbol{k}\bcdot\boldsymbol{r}_i}\Bigr|^{2},
  \label{eq:ST}
\end{equation}
where $S_{\mathrm{T}}$ is evaluated for each wavevector before the shell average. For random orientations $S_{\mathrm{T}}=1$, which is the incoherent limit. In carpet~I, whose field is a superposition by construction, \eqref{eq:ST} reproduces the measured toroidal spectrum mode by mode to one part in $10^{4}$ in the four variants.

In carpet~II ($\lambda_{\eta}=4$) we compute $S_{\mathrm{T}}$ from the measured positions and orientations, and find that it rises from $1.1$ at the lattice bound to $5.8$ at $k\ell=1.4$, the shell at which the measured excess is also largest (figure~\ref{fig:source}\textit{c}). The coherent sum reproduces the excess's dependence on wavenumber but overestimates its amplitude by a factor of $1.2$--$1.4$; the measured toroidal energy is $0.73$--$0.87$ of the coherent prediction across the band, with no wavenumber trend. Orientational coherence thus explains the whole of the excess. The remaining difference means that each swimmer emits less than an isolated one, which is expected in a dense layer of neighbours.

The alignment that produces this coherence is local. The nematic correlation of the orientations, $\langle\cos2(\theta_i-\theta_j)\rangle$ as a function of the separation, decays over $1.1$ mean spacings, and there is no global order. At the scale of the flow structures, a swimmer radiates in phase with about four nearest neighbours. The two carpets differ in how this alignment relates to the swimmers' positions. In the dipole carpet, steric contact aligns the swimmers only within the clusters that $S(k)$ already describes, so positions and orientations are correlated, and dividing by $S$ removes the excess. In the squirmer carpet, by contrast, the positions are anticorrelated while the orientations are correlated, and no structure factor of the positions can explain the excess. Short-ranged orientational order without global alignment is also what particle-based simulations find for sheets of pushers confined between two no-slip walls \citep{bardfalvy2024}. Our results show that this local order, although invisible in the structure factor, is enough to change what a carpet radiates.

\section{Transmission across the interface}
\label{sec:interface}

\begin{figure}
  \centerline{\includegraphics{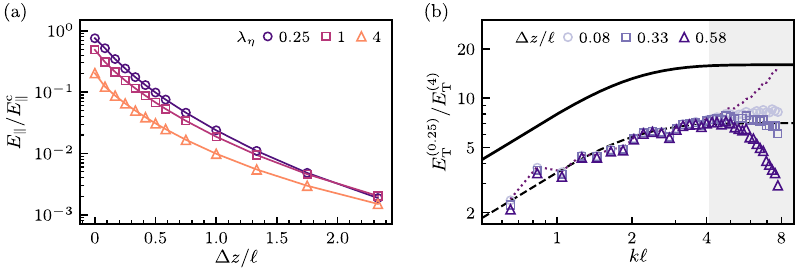}}
  \caption{Transmission across the interface of carpet~II. (\textit{a}) In-plane energy $E_{\parallel}$ on each plane versus height above the interface, for the three viscosity ratios, relative to its value $E_{\parallel}^{\mathrm{c}}$ on a plane inside the swimmer layer in the same run. (\textit{b}) Ratio of the toroidal spectra of the runs with $\lambda_{\eta}=0.25$ and $\lambda_{\eta}=4$ at three heights (symbols) and extrapolated to the interface (dotted line), obtained by fitting the exponential decay of each mode over $0.17\leq\Delta z/\ell\leq0.75$. The solid line is the clean-interface prediction \eqref{eq:ratio} and the dashed line is the same prediction multiplied by $0.44$. The shading marks the wavenumbers beyond the lattice bound of the run with $\lambda_{\eta}=4$.}
  \label{fig:interface}
\end{figure}

The three cases of carpet~II differ only in the viscosity of the upper fluid, and we use them to measure how much of the layer's flow reaches that fluid (figure~\ref{fig:interface}\textit{a}). The in-plane energy on the interfacial plane is about three quarters of that on a plane inside the swimmer layer for $\lambda_{\eta}=0.25$, about one half for $\lambda_{\eta}=1$ and one fifth for $\lambda_{\eta}=4$. Since the energy inside the layer differs much less between runs, the viscosity ratio affects the transmission much more than the source. A less viscous upper fluid thus receives more of the flow, as \eqref{eq:transmission} predicts, and this order holds over most of the stack. The curves converge with height because the coefficients $T$ of the three runs approach one another as the wavenumber decreases, and the advantage of a less viscous upper fluid lies at small scales, which the filter removes first. At the top of the stack, the two less viscous cases ($\lambda_{\eta}=0.25$ and $\lambda_{\eta}=1$) nearly coincide. For independent dipoles in layered fluids, the viscosity ratio was found to reshape the hydrodynamic fluctuations and to organise them into rolls set by the confinement \citep{barros2025,barros2026}. Here the same parameter acts on a self-organised layer, and the filter shows that its influence is confined to the scales that the fluid above removes first.

The clean-interface result \eqref{eq:ratio} can be tested without knowing the source, using the ratio of the toroidal spectra of two runs. Figure~\ref{fig:interface}(\textit{b}) shows this ratio for the pair with the largest contrast, $\lambda_{\eta}=0.25$ and 4. As \eqref{eq:ratio} requires, the ratio is the same at the three heights for $k\ell\geq1.2$, and it increases with wavenumber. Its magnitude, however, is $0.44$ of the prediction, a fraction nearly independent of wavenumber across the resolved band, so the contrast between the two upper fluids is less than half of that expected for a clean interface.

A factor of this form indicates a drag at the interface. The swimmers pressed against the interface form a dense layer of no-slip bodies that resists the tangential flow, and a drag $-\gamma\boldsymbol{u}_{\parallel}$ per unit area of interface replaces $\lambda_{\eta}$ in \eqref{eq:transmission} with $\lambda_{\eta}+\gamma/(\eta_1k)$. For $kH$ of order one, this adds a nearly constant term to the denominator of $T$ and reduces the transmission by a nearly constant fraction. Because the term is added to $\lambda_{\eta}$ and does not multiply it, it does not cancel in the ratio between two runs. The interface of carpet~II therefore transmits more layer flow when the upper fluid is less viscous, but with weaker contrast than a clean interface would give.

\section{Conclusions}
\label{sec:conclusions}

How far above an active carpet its signature reaches has been studied for swimmers that act independently, whose stirring decays algebraically with height \citep{mathijssen2018,guzmanlastra2021,aguayo2024,barros2025}. Here we revisited this question for carpets resolved in time, in which the swimmers move under the flow that they generate and, in the densest case, sustain a turbulent-like collective state, and we asked what the flow far above such a layer retains of its source. To this end, we measured the energy spectrum of the flow above two model active carpets as a function of height and compared it with what the source-free Stokes equations require in a fluid with no swimmers.

We have established that the swimmer-free fluid acts on every carpet as the same low-pass filter, and we have identified what survives it. Each toroidal mode decays as a pure exponential at a rate equal to its own wavenumber, and each poloidal mode carries an additional polynomial prefactor. Remarkably, both laws hold without adjustable parameters, to within about one per cent, for point dipoles above a wall and for resolved squirmers beneath an interface, simulated with a lattice-Boltzmann method that does not use the analytical solution. Because only the wavenumbers below the inverse height survive, a single exponent $\alpha$ sets the algebraic decay $\Delta z^{-(\alpha+1)}$ of the velocity variance, the linear growth of the energy-containing length and the collapse of the spectra measured at different heights. Its limiting value, $\alpha_{\infty}=2m-3$, follows from the far field of one swimmer and its hydrodynamic image, and it unifies in a single relation the $z^{-4}$ and $z^{-2}$ laws known for carpets on a rigid wall and beneath a free surface.

The two carpets differ in the spectrum that enters the filter. Interactions between point dipoles change the flow aloft mostly by rearranging the swimmers, an effect captured by the structure factor of their positions, whose long-wavelength slope then enters the measured $\alpha$. The squirmers, in contrast, align with their neighbours and radiate in phase, so that their carpet emits more than any incoherent superposition of the same swimmers could, and a coherent sum over the measured positions and orientations accounts for the excess. The interface above them transmits less of this flow as the viscosity of the upper fluid increases, although with a weaker contrast than a clean interface would give.

These results place the earlier description of active carpets in a broader frame. Carpet~I-0 reproduces that description, and the filter explains why its predictions are robust. The $z^{-4}$ and $z^{-2}$ laws \citep{guzmanlastra2021,aguayo2024} and the linear growth of the correlation length \citep{mathijssen2018} depend on the source only through $\alpha$, and hence survive interactions that merely rearrange the swimmers. Carpet~II goes beyond that description. Its swimmers evolve in time under their own flow, and the layer sustains an active turbulence that previous work on active carpets either imposed from a dry model or set aside \citep{mathijssen2018,barros2026}. The propagation through the fluid is unchanged, but the source is not, and the coherent emission that we find is absent by construction from any model of independent swimmers.

This connects active carpets with the active turbulence of dense suspensions \citep{wensink2012,dunkel2013,alert2022}, which is usually characterised by the spectrum inside the active layer \citep{bratanov2015,alert2020}. We show which part of that spectrum is seen in the passive fluid outside, namely a band-limited image dominated by its largest scales. \citet{yin2026} found that the coupling to the bulk fluid sets the vortex size of interfacial bacterial turbulence, and our results describe the converse problem, how a turbulent layer imprints on that bulk. \citet{perezestay2026} found that bacterial turbulence has no intrinsic length scale and that its vortices are sized by the confinement. Our results add that, whatever scale is selected inside the layer, the passive fluid above it imposes its own, proportional to the distance from the carpet, so far from the layer the observed flow is self-similar in height and only the exponent $\alpha$ remembers the source. A related low-pass behaviour arises when an active nematic film is coupled by friction to a liquid substrate \citep{spera2026}. In the geometry studied here, the cut-off is set by the observation height alone, independent of the activity. Finally, interactions between point dipoles did not produce collective flow at the density studied, consistent with the weak, short-ranged collective motion found for pushers whose motion is restricted to a plane \citep{skultety2024,bardfalvy2024}.

Two practical conclusions follow. First, a decay rate measured above a carpet contains no information about its source, and a decay law therefore cannot be used to classify the layer that produced it. The exponent $\alpha$ does contain that information, and scanning the velocity variance with height is sufficient to recover it. Second, a carpet's boundaries enter mainly through the image system, which fixes $\alpha_{\infty}$, while a viscosity contrast at the bounding surface modulates how much of the flow crosses it.

Our study opens several directions. The planes analysed above the squirmer carpet end before the asymptotic regime is reached, and the exponent of that carpet rests on the few wavenumbers below its spectral maximum and includes the transmission across the interface. It would therefore be interesting to follow the flow of a turbulent carpet further from the layer, and to vary the thickness and lateral size of the layer, which would also tell whether its spectral maximum is intrinsic or set by the confinement \citep{perezestay2026}. The interface studied here is idealised, flat and free of capillary and Marangoni stresses, and as realised it is loaded by the swimmers and is not a perfectly impermeable plane (\S\,\ref{sec:carpetII}). Natural interfaces are rarely so simple. One could consider deformable interfaces, surfactant-laden slicks \citep{carlson1987,voskuhl2022}, viscoelastic mucus layers \citep{figueroamorales2019}, or the thick and tilted carpets observed near fluid interfaces \citep{aguayo2024}. Carpets of pullers such as microalgae may radiate spectra with other exponents. The propagation laws derived here apply to all of them, because they require only a swimmer-free fluid above the layer.

Beyond these models, our results bear on how microbial layers shape their environment. The hydrodynamic fluctuations that active carpets drive enhance the diffusion of nutrients, oxygen, and particles in the fluid around them \citep{mathijssen2018,guzmanlastra2021,aguayo2024,barros2025}. Since a flatter input spectrum retains more energy at higher heights, the exponent $\alpha$ indicates how far this enhanced transport can extend. A layer whose swimmers cluster, or align and emit coherently, is expected to stir further into the bulk than the same swimmers acting independently. The corresponding measurement is within experimental reach. The flow beneath bacterial turbulence at an air--water interface has already been measured away from the bacterial layer \citep{yin2026}, and in a sufficiently deep layer a scan of its variance with depth would yield $\alpha$ without resolving a single swimmer. Because the filter requires only a swimmer-free fluid beyond a wall or an interface, it applies equally whether the boundary is a sediment, a mucus layer or the wall of a microchannel. Overall, the spectral description developed here provides a way to characterise surface-bound active matter, from the slicks of the sea surface microlayer to bacterial layers on host tissues and in microfluidic devices, through the flow that it drives in the surrounding fluid. This research highlights that the collective state of a microbial layer, not just the swimmers that form it, shapes the transport of matter in the environments it inhabits.

\backsection[Supplementary material]{Supplementary movie~1 is available at https://doi.org/10.1017/jfm.XXXX.}

\backsection[Acknowledgements]{We acknowledge the fruitful discussions with Felipe Barros and Iv\'an Gallo. This research was partially supported by the supercomputing infrastructure of the NLHPC (CCSS210001).}

\backsection[Funding]{J.P.C.M.~acknowledges AEI/MICINN and FSE+ for financial support under the call FPI 2023 Ref.~PREP2022-000148 and funding from ANID Doctorado Becas Chile 2023 No.~72230400. P. S. M. thanks Fondecyt Regular 1240281 for support. F.~G-L and P. S. M. acknowledge the support of Fondecyt Regular 1250913.}

\backsection[Declaration of interests]{The authors report no conflict of interest.}

\backsection[Data availability statement]{The data that support the findings of this study are available from the corresponding author upon reasonable request.}

\backsection[Author ORCIDs]{J. P. Carrillo-Mora \texorpdfstring{\orcidlink{0000-0002-0645-5538}}, \url{https://orcid.org/0000-0002-0645-5538};
\newline P. S. Moya \texorpdfstring{\orcidlink{0000-0002-9161-0888}}, \url{https://orcid.org/0000-0002-9161-0888};
\newline F. Guzm\'an-Lastra \texorpdfstring{\orcidlink{0000-0002-1906-9222}}, \url{https://orcid.org/0000-0002-1906-9222}}

\appendix

\section{Single-swimmer form factors}
\label{app:formfactors}

 The superposition tests of \S\,\ref{sec:source} require $\langle|\hat{g}(k,\Delta z)|^{2}\rangle$, the orientational average of the squared in-plane Fourier transform of the flow of one swimmer in the geometry of its carpet. A single swimmer with a single orientation is sufficient to compute it: $|\hat{g}|^{2}$ does not change when the swimmer is translated, and an average over its orientation is equivalent to an average over the direction of $\boldsymbol{k}$, which the shell average already performs. We do not derive this form factor analytically. Instead, we compute it with the simulator that generates each carpet, run with one swimmer and with the same parameters, grid and output planes, and we process the resulting field exactly as we process the fields of the carpets. The comparisons therefore contain no adjustable parameter.

For carpet~I we use the same field to test the limiting exponent of \S\,\ref{sec:farfield}. Multiplying its spectrum by $\mathrm{e}^{2k\Delta z}$ gives the spectrum that the swimmer emits, whose slope over the three longest wavelengths of the box is $2.98$, $2.87$ and $3.11$ when it is obtained from the planes at $z=5$, 10 and $20\,r_{\mathrm{p}}$, respectively. The variance obtained by integrating the form factor over wavenumber has a local logarithmic slope that changes from $-3.58$ at $z=10\,r_{\mathrm{p}}$ to $-3.95$ at $z=80\,r_{\mathrm{p}}$. The asymptotic $z^{-4}$ law of a point dipole above a no-slip wall is therefore approached only slowly.

For carpet~II the form factor is that of a single squirmer taken from the carpet with $\lambda_{\eta}=4$. We choose a body at the median height, keep its orientation, place it alone in the same box beneath the same interface and run the simulation until its flow is steady. The toroidal spectrum just above the interface changes very little over the second half of the run, and we average the snapshots of that half. Only the toroidal component is compared, because it propagates in the same way for the carpet and for the isolated swimmer, whatever their poloidal offsets $z_0$. The ratio of the toroidal spectra of the two fields must then be independent of height, and we find that its median over the shells has the same value on the twelve planes of the stack. The band-integrated values are taken just above the interface, because higher up the shells of large $k$ are below the floor set by numerical precision.

The isolated squirmer reaches a steady position with its centre $5.1$ lattice units above the wall, whereas the median height of the centres in the carpet is $7.0$. By \eqref{eq:transmission}, a source at the lower of these heights transmits a fraction $[\sinh(5.1k)/\sinh(7.0k)]^{2}$ of the energy, with $k$ in lattice units. This fraction is between $0.43$ and $0.53$ over the resolved band. Rescaling the form factor to the height of the carpet reduces the band-integrated bare ratio from $5.3$ to $2.6$, the value given in \S\,\ref{sec:coherent} and table~\ref{tab:inputs}. In one respect the excess remains a lower bound, because the isolated squirmer has a single inclination to the wall, whereas the swimmers of the carpet have a distribution of inclinations.

The orientational factor $\sin2(\theta-\varphi_{\boldsymbol{k}})$ of \eqref{eq:ST} accounts for about nine tenths of the toroidal power of the isolated squirmer in the resolved band, and the remainder is a polar term. The two ends of the interval $0.73$--$0.87$ given in \S\,\ref{sec:coherent} for the ratio of the measured spectrum to the coherent prediction correspond to the two extreme assumptions about the phase with which that term is summed.

\bibliographystyle{jfm}
\bibliography{jfm}

\end{document}